\documentclass[aps,prl,reprint,floatfix,superscriptaddress,longbibliography,nobibnotes]{revtex4-2}
\usepackage[T1]{fontenc}
\usepackage{amsmath,amssymb,mathrsfs,graphicx,booktabs}
\usepackage[colorlinks=true,citecolor=blue,linkcolor=blue,urlcolor=blue]{hyperref}
\newcommand{\ii}{\mathrm{i}}
\newcommand{\msw}{m_{\mathrm{SW}}}
\newcommand{\mphi}{m_{\phi}}
\newcommand{\Bz}{B_0}
\newcommand{\vp}{\varpi}

\newcommand{\Rc}{\mathcal R}
\newcommand{\Xil}{\Xi_{\rm ext}}

\hypersetup{pdftitle={Polarization Lifetime Reversals for Massive Vector Fields near Extremal Kerr Black Holes},pdfauthor={Peng Yang, Masataka Matsumoto, Xian-Hui Ge, Kilar Zhang}}
\ifdefined\pdfglyphtounicode
  \IfFileExists{glyphtounicode-cmex.tex}{\input{glyphtounicode-cmex.tex}}{}
\fi
\begin{document}
\raggedbottom
\title{Polarization Lifetime Reversals for Massive Vector Fields\texorpdfstring{\\}{ }near Extremal Kerr Black Holes}
\author{Peng Yang}
\email[Email: ]{yangpeng522@shu.edu.cn}
\affiliation{Department of Physics and Institute for Quantum Science and Technology, Shanghai University, 99 Shangda Road, Shanghai 200444, China}
\author{Masataka Matsumoto}
\email[Email: ]{mmatsumoto173@g.chuo-u.ac.jp}
\affiliation{Department of Physics, Chuo University, 1-13-27 Kasuga, Bunkyo-ku, Tokyo 112-8551, Japan}
\affiliation{Department of Physics and Institute for Quantum Science and Technology, Shanghai University, 99 Shangda Road, Shanghai 200444, China}
\author{Xian-Hui Ge}
\email[Corresponding author: ]{gexh@shu.edu.cn}
\affiliation{Department of Physics and Institute for Quantum Science and Technology, Shanghai University, 99 Shangda Road, Shanghai 200444, China}
\author{Kilar Zhang}
\email[Corresponding author: ]{kilar@shu.edu.cn}
\affiliation{Department of Physics and Institute for Quantum Science and Technology, Shanghai University, 99 Shangda Road, Shanghai 200444, China}
\affiliation{Shanghai Key Lab for Astrophysics, Shanghai Normal University, 100 Guilin Road, Shanghai 200234, China}
\affiliation{Shanghai Key Laboratory of High Temperature Superconductors, Shanghai 200444, China}
\begin{abstract}
The lifetime ordering of the two transverse modes of the corotating Proca dipole reverses repeatedly as a Kerr black hole approaches extremality. Along certain sequences of crossings, the absorbed fractions in the two channels at $M\omega=1/2$ differ by $5.60$ percentage points in the massless limit. Averaging over a narrow flat band of fixed width about this frequency restores equality. A Seiberg--Witten connection formula for a confluent extended Heun equation corrects the ordering predicted by leading near horizon matching and yields the spin and absorption contrast at the first crossing.
\end{abstract}
\maketitle

Electromagnetic duality gives the two Maxwell polarizations on Kerr equal damping rates and equal absorbed fractions~\cite{FrolovKrtous:2019Duality,Berti:2009kk,Berti:2025hly}. A vector mass $\mu$ breaks duality and adds a longitudinal polarization~\cite{Rosa:2011my,Pani:2012bp}. At fixed subextremal spin both equalities are recovered as $\mu\to0$. Near extremality the two transverse modes can have exactly equal lifetimes while their absorption contrast remains finite in this limit. A lifetime fixes only the imaginary part of a quasinormal frequency. The real part enters the phase of the wave returning from the exterior.

\begin{figure}[!t]
\centering\includegraphics[width=\columnwidth]{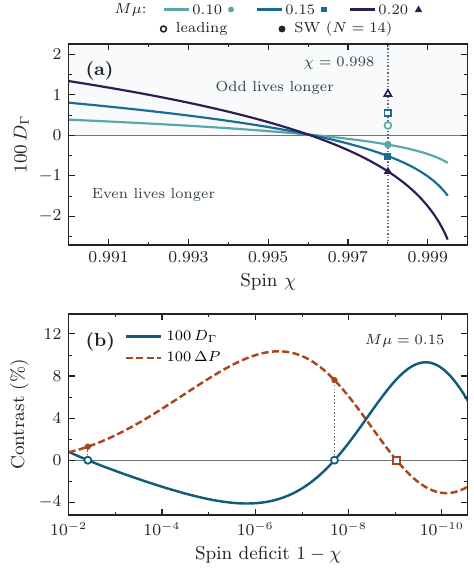}
\caption{Lifetime and absorption crossings occur at different spins. (a) Radial integration for three field masses. At $\chi=0.998$ open symbols give leading matching and filled symbols the order 14 Seiberg--Witten calculation. (b) The two contrasts from direct integration at $M\mu=0.15$. An open circle marks each lifetime crossing, with the absorption contrast at that spin indicated by a dot. The square marks equal absorption.}
\label{fig:reversals}
\end{figure}

We consider the fundamental corotating dipole ($\ell=\mphi=1$, overtone $n=0$) on a Kerr black hole of mass $M$ and spin $\chi=a/M$. For the light fields studied here the odd vector mode outlives the even vector mode at $\chi=0.99$~\cite{Percival:2020skc}, but by the thin disk reference spin $\chi=0.998$~\cite{Thorne:1974ve} the ordering has reversed [Fig.~\ref{fig:reversals}(a)], and further reversals follow as $\chi\to1$.

For each parity $p={\rm e,o}$ we compare the damping rate $\Gamma_p=-\operatorname{Im}\omega_p$ of the free mode with the fraction $P_p$ of incident energy absorbed in the same channel. We take equal incident energies in the two channels at $M\omega_c=1/2$, the corotation frequency of the extremal hole. The two contrasts are
\begin{equation}
 D_\Gamma=\frac{2(\Gamma_{\rm e}-\Gamma_{\rm o})}{\Gamma_{\rm e}+\Gamma_{\rm o}},
 \qquad \Delta P=P_{\rm e}-P_{\rm o}.
 \label{eq:contrast}
\end{equation}
Positive $D_\Gamma$ means that the odd mode lives longer. At $M\mu=0.15$, the first two lifetime crossings give $\Delta P=0.01284$ and $0.07615$, respectively [Fig.~\ref{fig:reversals}(b)]. Between the second and third crossings the two channels absorb equally at a spin where $D_\Gamma=+7.68\%$.

To determine these crossings at finite spin, we extend our earlier Seiberg--Witten (SW) treatment of the Schwarzschild Proca odd vector and monopole sectors~\cite{Ge:2025yqk} to Kerr spacetime~\cite{CompanionPRD} via the extended Heun equation~\cite{Yang:2026xrz}. At $\chi=0.998$, the resulting formula predicts a longer lifetime for the even mode, whereas leading near horizon matching favors the odd mode.

\emph{Two measurements of a scattering phase.}---We set $G=c=\hbar=M=1$, use $e^{-\ii\omega\tau+\ii\mphi\phi}$, and write $\epsilon=1-\chi$, $x=(M\mu)^2$, $r_\pm=1\pm\sqrt{1-a^2}$ and $g=r_+-r_-$. Frequencies within a thermal width of corotation are described by
\begin{equation}
 \vp=\frac{\omega-\mphi\Omega_H}{2\pi T_H},\qquad
 \Omega_H=\frac{a}{2r_+},\qquad T_H=\frac{g}{8\pi r_+}.
 \label{eq:scale}
\end{equation}
The carrier $\omega_c$ has $\vp_c=1+2\epsilon/g\to1$, and a zero damped mode has bounded complex $\vp_p$ as $g\to0$. Neglecting the returning wave gives the standard estimate $\Gamma_p=\pi T_H$~\cite{Detweiler:1980gk,Hod:2008zz,Yang:2012pj} for both parities and cannot order them.

The ordering is set by a wave that leaves the near horizon region and returns. In the overlap $g\ll r-r_+\ll1$ the separated Proca equation~\cite{Lunin:2017drx,Krtous:2018bvk,Frolov:2018ezx,Dolan:2018dqv} admits the powers $(r-r_+)^{-1/2\pm\ii\delta}$, which for real $\delta>0$ carry opposite fluxes~\cite{Bardeen:1999px,Gralla:2017lto}. Propagation along the throat shifts their relative phase by $-2\delta\ln g$ without attenuation. Such oscillations are known for massless Kerr fields~\cite{Gruzinov:2007,Yang:2013uba,Bredberg:2009,Hartman:2009}. For a massive vector, angular regularity splits the index (End Matter),
\begin{equation}
 \delta_{\rm e,o}^2=\delta_M^2\pm1.3472\,x+O(x^2),\qquad
 \delta_M\simeq0.383916 .
 \label{eq:indices}
\end{equation}

Let $r_H$ and $r_F$ be the reflection amplitudes for incidence from the overlap toward the horizon and toward infinity. Their product $\mathcal J=r_Hr_F$ is independent of the phase convention for the two waves. With $p$ suppressed, leading near horizon matching gives
\begin{align}
 f_\delta(z)&=\Gamma(z+2\ii\delta)/\Gamma(z),\quad
 z(v)=\tfrac12-\ii(v-1+\delta),\notag\\
 \mathcal J(v)&=\frac{s}{f_\delta(z(v))},\qquad
 s=\frac{(2k_0g)^{-2\ii\delta}}{\Rc_\delta e^{\pi\delta}},
 \label{eq:master}
\end{align}
where $v$ denotes a value of $\vp$, $k_0=(1/4-x)^{1/2}$, and $\Rc_\delta$ is given in the End Matter. A free mode reproduces itself after one round trip, so $\mathcal J(\vp_p)=1$ to leading order.

At real frequency the same reflections add coherently: each round trip multiplies the amplitude by $\mathcal J$, and the signed transmission factors at the two ends are $1-A$ and $1-B$. With $A=|r_H|^2$, $B=|r_F|^2$ and $C_j=\cosh[\pi(j-\delta)]/\cosh[\pi(j+\delta)]$, one obtains
\begin{align}
 \mathcal P(v)&=\frac{(1-A)(1-B)}{|1-\mathcal J(v)|^2}+o(1),\notag\\
 A&=C_1 C_{v-1},\qquad B=e^{-2\pi\delta}C_{(1-2x)/(2k_0)} .
 \label{eq:power}
\end{align}
Here $\mathcal P=1-|A_{\rm out}/A_{\rm in}|^2$ is the signed Proca greybody factor for incidence from infinity~\cite{Calza:2026}, negative in the superradiant regime, and $P_p=\mathcal P_p(\vp_c)$. Eliminating $s$ gives the leading line shape from one complex pole and its index,
\begin{equation}
 \mathcal J(v)=\frac{f_\delta(z(\vp_p))}{f_\delta(z(v))}+o(1).
 \label{eq:bridge}
\end{equation}
At the first lifetime crossing for $M\mu=0.15$, the damping rates coincide but the real parts of the two poles still differ by $1.885\times10^{-3}/M$.

\emph{Repeated reversals.}---For $0<\delta\leq1/2$ the inverse $Z_\delta(s)$ of $f_\delta$ with $Z_\delta(0)=0$ is holomorphic on the full phase disk (End Matter), so that
\begin{equation}
 \gamma_p\equiv\frac{\Gamma_p}{2\pi T_H}
 =\tfrac12-\operatorname{Re}Z_{\delta_p}(s_p)+o(1).
 \label{eq:scaled-law}
\end{equation}
With $u=-\ln g$ the phase is $\arg s_p=2\delta_p u+\phi_p$. Each scaled damping rate oscillates about $1/2$ with zero mean deviation, since every nonconstant term of the Taylor series averages to zero. The smaller fundamental frequency occurs in only one of the two profiles, with nonzero amplitude since $Z'_\delta(0)=1/\Gamma(2\ii\delta)$. For distinct positive indices the leading difference is therefore a nonconstant almost periodic function of zero mean, which returns to both signs with excursions bounded away from zero even for commensurate periods. Uniform matching transfers the reversals to the exact modes~\cite{CompanionPRD}. The argument applies on simple angular branches near the Maxwell limit; the odd index reaches zero near $M\mu=0.331$.

\begin{figure}[!t]
\centering\includegraphics[width=\columnwidth]{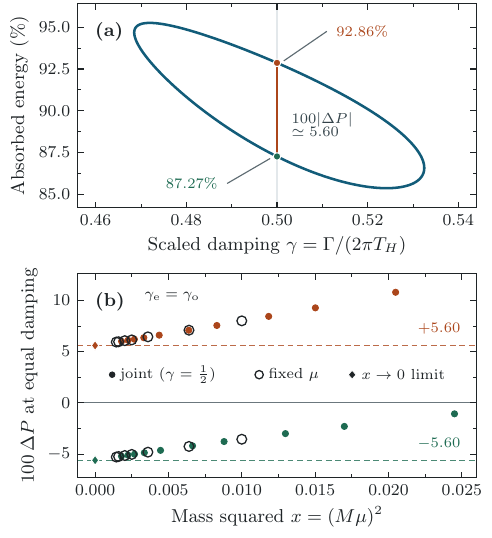}
\caption{Absorption distinguishes modes with equal lifetimes. (a) One circuit of the limiting phase gives two absorbed fractions at $\gamma=1/2$. (b) Direct solutions of $\gamma_{\rm e}=\gamma_{\rm o}=1/2$ (filled circles) approach two signed differences as $x\to0$ (diamonds). Open circles indicate crossings found by varying only the spin at each prescribed mass.}
\label{fig:envelope}
\end{figure}

\emph{Equal lifetimes with unequal absorption.}---Let $G(\theta)$ and $P(\theta)$ be the limiting functions in Eqs.~\eqref{eq:scaled-law} and~\eqref{eq:power} at $x=0$, $s=\rho e^{\ii\theta}$ and $\rho=e^{-\pi\delta_M}C_1(\delta_M)\simeq0.0273821$, with $v=1$ for the incident wave. In Fig.~\ref{fig:envelope}(a) the damping $\gamma=1/2$ occurs at two phases with different $P$. There $Z_{\delta_M}=\ii y$ is imaginary, so that
\begin{equation}
 \frac{y\sinh\pi y}{(y+2\delta_M)\sinh[\pi(y+2\delta_M)]}=\rho^2.
 \label{eq:iy}
\end{equation}
The two simple roots near zero are $y_+\simeq0.0343495$ and $y_-\simeq-0.0297515$. At the corresponding phases $\alpha_\pm=\arg f_{\delta_M}(\ii y_\pm)$ the absorbed fractions are
\begin{equation}
 P(\alpha_+)\simeq0.928636,\qquad P(\alpha_-)\simeq0.872673 .
 \label{eq:equal-powers}
\end{equation}

Both phases can occur on the same black hole. The phase difference of the two parities grows slowly, at $2(\delta_{\rm e}-\delta_{\rm o})\simeq7.018\,x$ per unit $u$. At any sufficiently small fixed $x>0$ there are arbitrarily large $u$ at which this difference, including the constant offsets, equals $\alpha_+-\alpha_-$ modulo $2\pi$. A shift of at most $\pi/(2\delta_{\rm o})$ then puts the odd phase at $\alpha_-$ and leaves the even one within $O(x)$ of $\alpha_+$. Since $G$ crosses $1/2$ with opposite slopes there, a further $O(x)+o_{g\to0}(1)$ shift gives an exact sign changing zero of $D_\Gamma$, and exchanging the targets reverses $\Delta P$. Thus there are sequences of crossings along which, as $x\to0^+$,
\begin{equation}
 D_\Gamma=0,\qquad \Delta P\longrightarrow\pm0.0559634 .
 \label{eq:contrast-ties}
\end{equation}
By tuning both mass and spin, one can impose $\Gamma_{\rm e}=\Gamma_{\rm o}=\pi T_H$ exactly [Fig.~\ref{fig:envelope}(b) and End Matter]. At fixed mass, successive crossings sample different phase pairs: for $M\mu=0.05$, two lifetime crossings at $-\log_{10}\epsilon\simeq157.16$ and $160.71$ yield $\Delta P=+0.0615$ and $-0.0502$.

At fixed subextremal spin both contrasts vanish as $x\to0$, whereas near extremality their upper envelopes remain nonzero: $\lim_{x\to0^+}\limsup_{\chi\to1^-}|\Delta P|\simeq0.098842$ and $\lim_{x\to0^+}\limsup_{\chi\to1^-}|D_\Gamma|\simeq0.127809$, generally at different spins~\cite{CompanionPRD}.

\emph{Frequency resolution.}---For equal incident energy spectra, let $\overline P_p$ be the energy weighted average over a band centered on $\omega_c$. In the extremal limit, a flat spectrum of full width $2\pi T_H$ samples $1/2\leq v\leq3/2$ and gives $|\Delta\overline P|\to0.06418$ along either sequence. Such a band requires a preparation time of order $1/T_H$.

More generally, let the normalized spectral density have support $|M\omega-1/2|\leq W$ and be bounded by $C/W$, with $C$ independent of the small parameters. For sufficiently small $g$, $W$ and $x$ we find
\begin{equation}
 |\Delta\overline P|\leq C' x\big[1+|\ln(g+4W)|\big].
 \label{eq:width}
\end{equation}
The reason is that an offset from corotation cuts off the phase accumulation in the throat. For such spectra, a band of fixed width therefore restores Maxwell equality uniformly as $x\to0$, and a contrast bounded away from zero requires both the spin deficit and the bandwidth to be exponentially small in $1/x$.

A finite contrast can survive even when the band spans many thermal widths. On the exact half rate sequence with $(\alpha_{\rm e},\alpha_{\rm o})=(\alpha_+,\alpha_-)$, take flat bands with $g+4W$ proportional to $g^\xi$ up to bounded factors, for any fixed $0<\xi<1$; their widths in thermal units diverge. A bounded adjustment of $\ln W$ sets the mean phase, and the relative phase tends to $2\xi\lambda_*$, where $2\lambda_*$ is the positive difference of the two target phases modulo $2\pi$ (End Matter). At $\xi=1/2$, one such choice gives
\begin{equation}
 \Delta\overline P\to 0.0070195,\qquad W/g\to\infty .
 \label{eq:wide}
\end{equation}
The limiting contrast is $0.702$ percentage points, compared with $5.60$ for monochromatic incidence on the same sequence~\cite{CompanionPRD}. The preparation time grows as $g^{-1/2}$, more slowly than the mode lifetime.

\emph{Locating the first crossing.}---The first reversal occurs before the two throat phases have drifted far apart. At small mass its location is therefore governed by the fixed spin response $D_\Gamma=x\Xi(\chi)+O(x^2)$. For an isolated nonresonant Maxwell doublet with simple poles in each parity sector and no scalar resonance, duality and a principal tensor virial identity give opposite complex shifts at order $x$~\cite{CompanionPRD}, so that $\Xi=2\,\partial_x\ln\Gamma_{\rm e}|_0$. The first two numerical zeros of $\Xi$ occur at $\chi\simeq0.996295$ and $\epsilon\simeq2.475\times10^{-8}$. At $\chi=0.998$ leading near horizon matching gives $\Xil=+0.24844$, whereas direct differentiation at finite spin gives $\Xi=-0.23044$~\cite{CompanionPRD}; the sign error persists for arbitrarily small positive masses. To recover the ordering, we expand the connection formula in the horizon gap while retaining the spin dependence of the scattering phase.

\emph{The finite spin connection.}---A single SW gauge node suffices for the Teukolsky equation~\cite{Aminov:2020yma,Bonelli:2021uvf} and for the Schwarzschild sectors discussed above~\cite{Ge:2025yqk}. In both cases the radial equation is of confluent Heun type. For Kerr Proca the angular eigenvalue $\nu$ introduces two more poles, at $r=\pm\ii/\nu$ [Eq.~\eqref{eq:radial}]. A first order system removes both, and projection onto a radiation eigenvector leaves one apparent point $r_A$, with normal form exponents $-1/2$ and $3/2$, where no boundary data are imposed.

The extended Heun equation~\cite{Yang:2026xrz} associates $n+3$ regular singular points with a quantum $SU(2)^n$ curve~\cite{Gaiotto:2009we,Nekrasov:2013xda}, and its decoupling limit~\cite{Yang:2026dpt} merges two points into a rank one irregular singularity. Here $n=2$, leaving the two horizons and $r_A$ as the three regular points. The same two node connection formula applies to all three Kerr Proca polarizations, with the angular eigenvalue selecting the parameters on each regular branch.

With $h_A=r_A-r_+$, $Z=(r-r_+)/h_A$ and $q=+\ii\sqrt{\omega^2-x}$ continued from scattering, the couplings, external parameters and Coulomb parameters in units $\epsilon_1=1$ are
\begin{align}
 t&=-g/h_A,\quad L=2qh_A,\quad a_1=1,\notag\\
 (a_0,a_t)&=\frac{\ii}{g}(2r_+\omega-a\mphi,2r_-\omega-a\mphi),\notag\\
 \msw&=\tfrac12+(2\omega^2-x)/q,\quad (b_1,b_2)=(\Bz,b).
 \label{eq:dictionary}
\end{align}
The trace around the horizon pair is $2\cos(2\pi b)$. With $D_j=1/4-a_j^2$, the confluent extended Heun equation $\psi_{ZZ}+Q\psi=0$ has the potential
\begin{align}
 Q={}&\frac{D_0}{Z^2}+\frac{D_t}{(Z-t)^2}-\frac{3}{4(Z-1)^2}
       +\frac{\msw L}{Z}-\frac{L^2}4\notag\\
 &+\frac{u_t}{Z(Z-t)}+\frac{s_A+1/2}{Z(Z-1)}.
 \label{eq:extended}
\end{align}
The angular eigenvalue fixes the position and residue of the apparent point at $Z=1$, and the absence of a logarithm fixes $u_t$ (End Matter). Fusion at this point imposes $\Bz=b+1/2$ on our branch, leaving two of the four connection channels~\cite{Bonelli:2022ten,CompanionPRD}.

Since $tL=-2qg$, the two surviving terms of the incident amplitude differ by a power of the Hawking temperature. Retaining the finite spin exponent gives
\begin{equation}
 A_{\rm in}\propto 1+X,\qquad X=\Phi\,T_H^{2\Bz},\qquad
 \Bz\to\ii\delta .
 \label{eq:qnm}
\end{equation}
Here $\Phi$ is regular at fixed scaled frequency away from resonances and poles of the prefactor. The pole condition is $X=-1$; at real frequency on the negative hyperbolic monodromy branch, the same ratio gives $\mathcal J=-1/X$, while $\Bz$ and the boundary exponents determine the two reflectivities~\cite{Castro:2013,CompanionPRD}.

\begin{table}[t]
\caption{Largest absolute errors relative to direct radial integration at $\chi=0.998$, taken over the three damping contrasts in Fig.~\ref{fig:reversals}(a) and the six absorbed fractions at $M\omega_c=1/2$, respectively. SW order $N$ denotes the $[N/2,N/2]$ diagonal Pad\'e approximant in $t$ at fixed $L$; leading matching sets $\vp_c=1$. Contrasts are fractions.}
\label{tab:validation}
\begin{ruledtabular}
\begin{tabular}{lcc}
Approximation & $|D_\Gamma^{\rm calc}-D_\Gamma^{\rm rad}|$ & $|P^{\rm calc}-P^{\rm rad}|$\\
\colrule
Leading matching & $1.91\times10^{-2}$ & $1.73\times10^{-2}$\\
SW, $N=2$ & $3.50\times10^{-3}$ & $4.07\times10^{-4}$\\
SW, $N=6$ & $1.04\times10^{-6}$ & $1.46\times10^{-7}$\\
SW, $N=10$ & $2.23\times10^{-9}$ & $1.10\times10^{-11}$\\
SW, $N=12$ & $1.61\times10^{-10}$ & $1.06\times10^{-12}$\\
\end{tabular}
\end{ruledtabular}
\end{table}

\emph{Predictions at finite spin.}---We solve $X=-1$ at complex frequency and recompute the angular eigenvalue and $X$ at the real carrier. The same SW connection fixes the radial phase at both frequencies. Table~\ref{tab:validation} compares the predictions with direct integration. At $\chi=0.998$ the second order approximation correctly predicts which mode lives longer for all three masses in Fig.~\ref{fig:reversals}(a), whereas at $\chi=0.997$ it gives the wrong ordering in every case~\cite{CompanionPRD}.

In each approximation we locate the first zero of $D_\Gamma$ and evaluate $\Delta P$ at that spin. At $M\mu=0.15$ leading near horizon matching gives $(\epsilon,\Delta P)=(0.000978,0.02683)$, whereas the order 14 SW prediction and the independent radial result are
\begin{align}
 (\epsilon,\Delta P)_{\rm SW}&=(0.00388988484,0.01283540673),\notag\\
 (\epsilon,\Delta P)_{\rm rad}&=(0.00388988457,0.01283540719).
 \label{eq:prediction}
\end{align}
At the crossing predicted by leading matching, retaining the exact carrier detuning reduces the relative error in $\Delta P$ from $109\%$ to $87\%$. At SW order 14, the shift in the predicted crossing spin accounts for almost all of the relative error of $3.6\times10^{-8}$~\cite{CompanionPRD}.

As $\mu\to0$, the first lifetime crossing approaches $\chi\simeq0.996295$ and the absorption contrast vanishes. Closer to extremality, even a small mass can produce a finite phase difference across the throat. Along sequences of crossings with $(M\mu)^2|\ln g|$ of order unity, the absorbed fractions at $M\omega_c=1/2$ can then differ by $5.60$ percentage points in the massless limit. Averaging over a narrow flat band of fixed width about $\omega_c$ restores equality.

\begin{acknowledgments}
\emph{Acknowledgments.}---We would like to thank SangJin Sin, Futoshi Yagi, Yang Lei, Hongfei Shu, Rui-Dong Zhu and Yi-Rong Wang
for helpful discussions. Generative AI tools assisted with the writing, literature research, coding, and results checking. The study was partially supported by NSFC, China (Grant No.~12275166 and No.~12675074).
The work of M.M. is supported by Shanghai Sci-tech Co-research Program (Grant No.~25HB2700600) and the Scholarship Fund for Young Researchers from the Promotion and Mutual Aid Corporation for Private Schools of Japan.
K.Z. (Hong Zhang) is supported by
a classified fund from Shanghai Municipality.
\end{acknowledgments}

\emph{Data availability.}---More technical details supporting this Letter are included in the companion paper~\cite{CompanionPRD}.

%
\onecolumngrid
\clearpage
\twocolumngrid
\begin{center}\textbf{End Matter}\end{center}
\setcounter{equation}{0}
\renewcommand{\theequation}{A\arabic{equation}}
\renewcommand{\theHequation}{A.\arabic{equation}}

\emph{Radial waves and the absorbed fraction.}---With $\Delta=(r-r_+)(r-r_-)$, $Q_r=1+\nu^2r^2$, $c=a^2\omega-a\mphi$, $K_r=\omega r^2+c$ and $\sigma=\omega-\nu^2c$, and with the separation parameter $\nu$ fixed by angular regularity~\cite{Frolov:2018ezx,Dolan:2018dqv}, the radial equation reads
\begin{equation}
 Q_r\left(\frac{\Delta}{Q_r}R'\right)'+
 \left[\frac{K_r^2}{\Delta}+\frac{2-Q_r}{Q_r}\frac{\sigma}{\nu}
       -\frac{Q_r\mu^2}{\nu^2}\right]R=0 .
 \label{eq:radial}
\end{equation}
Let $\nu_0$ denote the angular eigenvalue at $a=1$, $\omega=\mphi/2$. The radial indicial equation then gives
\begin{align}
 \delta^2&=\mphi^2-\tfrac14+\lambda_0-(1+\nu_0^2)x/\nu_0^2,\notag\\
 \lambda_0&=\mphi(1-\nu_0^2)/(2\nu_0).
\end{align}
Differentiating the even and odd angular roots $\nu_0$ gives Eq.~\eqref{eq:indices}~\cite{CompanionPRD}.

For real $\omega>\mu$ and real $\nu$ the current $(\Delta/Q_r)\operatorname{Im}(\bar R R')$ is constant. Unit incoming and outgoing waves at infinity are conjugates with fluxes $\mp k/\nu^2$, $k=\sqrt{\omega^2-x}$, and equal energy normalizations~\cite{Calza:2026}. Let $H$ be ingoing at the horizon and $F$ outgoing at infinity, with coefficients $H_\pm$ and $F_\pm$ in a conjugate overlap basis with $+$ outward. With $r_H=H_+/H_-$ and $r_F=F_-/F_+$, expanding $H=A_{\rm out}F+A_{\rm in}\bar F$ gives
\begin{equation}
 \frac{A_{\rm out}}{A_{\rm in}}
 =\frac{r_H\bar F_+-\bar F_-}{F_+-r_H F_-}.
 \label{eq:refl}
\end{equation}
Subtracting its squared modulus from unity gives Eq.~\eqref{eq:power} in this basis.

\emph{Matching.}---With $j_1=\mphi=1$, $j_2=(1-2x)/(2k_0)$ and $w_0=\tfrac12-\lambda_0$, define
\begin{equation}
 U_j=\frac{\Gamma(2\ii\delta)}{\Gamma(-2\ii\delta)}
 \frac{\Gamma(\tfrac12-\ii j-\ii\delta)}{\Gamma(\tfrac12-\ii j+\ii\delta)}.
\end{equation}
The ingoing hypergeometric wave and the outgoing extremal Whittaker solution yield, respectively~\cite{CompanionPRD},
\begin{align}
 r_H&=g^{-2\ii\delta}U_{j_1}/f_\delta(z(v)),\notag\\
 r_F&=(2k_0)^{-2\ii\delta}e^{-\pi\delta}U_{j_2}
 \frac{w_0-\ii\delta}{w_0+\ii\delta}.
\end{align}
Thus $\Rc_\delta^{-1}=U_{j_1}U_{j_2}(w_0-\ii\delta)/(w_0+\ii\delta)$, and the identity $|\Gamma(1/2+\ii y)|^2=\pi/\cosh\pi y$ gives $A,B$ in Eq.~\eqref{eq:power}. The matching error is uniform on compact real detunings and in a neighborhood of the fundamental pole~\cite{CompanionPRD}.

\emph{Inverse branch.}---On the rectangle $Q$ defined by $|\operatorname{Re}z|<1/2$, $-\delta<\operatorname{Im}z<1$, $f_\delta$ has no poles and a single, simple zero at $z=0$. On the lower edge $|f_\delta|=1$. On the other edges $-\ln|f_\delta|$ is the integral of $\operatorname{Im}\psi(\operatorname{Re}z+\ii y)$ from $\operatorname{Im}z$ to $\operatorname{Im}z+2\delta$, with $\psi$ the digamma function. For $y>0$ extending its series to all integer translates bounds the integrand by $\pi\sinh(2\pi y)/[\cosh(2\pi y)-\cos(2\pi\operatorname{Re}z)]$, at most $\pi\coth\pi$ on these paths, and negative $y$ only decreases the integral. For $j_{1,2}\geq1$ and $0<\delta\leq1/2$, $\rho_\delta=|s|$ obeys
\begin{equation}
 \rho_\delta\leq e^{-\pi\delta[1+2\tanh(\pi/2)]}
 < e^{-2\pi\delta\coth\pi}\leq\min_{\partial Q}|f_\delta|.
\end{equation}
Rouch\'e's theorem then gives a unique simple root for every $s$ in the closed disk, and hence the analytic inverse.

\emph{Simultaneous half rates.}---Let $\Delta_\delta=\partial_x(\delta_{\rm e}-\delta_{\rm o})|_0\simeq3.50908$, $\lambda=\Delta_\delta xu$, and $\theta=2\delta_Mu+\phi_M$ with $\phi_M=\arg(s|_{g=1,x=0})$. At bounded $\lambda$ the two phases are $\theta\pm\lambda+O(x)$. Assign $(\alpha_{\rm e},\alpha_{\rm o})$ either ordering of $(\alpha_+,\alpha_-)$ and take
\begin{align}
 \lambda_*&=(\alpha_{\rm e}-\alpha_{\rm o}+2\pi k)/2\in(0,\pi),\notag\\
 u_j&=\frac{\alpha_{\rm e}+\alpha_{\rm o}+2\pi(2j+k)-2\phi_M}{4\delta_M},
\end{align}
where $k$ is an integer. Write $\Delta u=u-u_j$, $\Delta\lambda=\lambda-\lambda_*$, and $x=\lambda/(\Delta_\delta u)$. Near the origin, $\gamma_p-1/2$ equals $G(\alpha_p+2\delta_M\Delta u\pm\Delta\lambda)-1/2$ up to a uniform error $O(x+x^2u+g[1+|\ln g|])=O(j^{-1})$~\cite{CompanionPRD}. The limiting Jacobian determinant $-4\delta_M G'(\alpha_{\rm e})G'(\alpha_{\rm o})$ is nonzero by Eq.~\eqref{eq:iy}. On a circle of radius $R/j$ with sufficiently large fixed $R$, the linear term dominates the errors, preserving winding number $\pm1$ and giving an exact zero inside for every sufficiently large $j$.

\emph{Resolution bound.}---Let $d_\omega=M\omega-1/2$, $s_*=g+4|d_\omega|$, $\beta=g/s_*$ and $y=(r-r_+)/s_*$. In the overlap $Y s_*\leq z_r=r-r_+\leq\eta_0$, the vector $z_r^{1/2}(R,z_r R')$ evolves in $\ln z_r$ with a constant matrix of eigenvalues $\pm\ii\delta$ plus a remainder whose norm and $x$ derivative are uniformly $O(z_r+s_*/z_r)$. Both transfer directions are bounded, so one derivative in $x$ costs at most $O(1+|\ln s_*|)$.

For fixed large $Y$ the near data and their $x$ derivatives are bounded up to an overall phase, also as $\beta\to0$. Let $\varsigma=\operatorname{sgn}d_\omega$. In the coordinate $d\tau_y=dy/[y(y+\beta)]$ the local wave number $K_r/s_*$ at $y=0$ tends to $\varsigma/2$ as $(s_*,\beta)\to(0,0)$, and diagonalization near zero after removing the first derivative leaves a coupling $O(y(y+\beta))$, uniformly integrable in $\tau_y$. Away from $\beta=0$ the ingoing Frobenius solution is regular in the parameters. The far data are smooth, and the limiting incoming determinant stays away from zero after removal of the common near column factor $s_*^{1/2}$~\cite{CompanionPRD}. Since duality gives identical absorption at $x=0$, $|\mathcal P_{\rm e}(\omega)-\mathcal P_{\rm o}(\omega)|\leq C_{\rm bnd} x(1+|\ln s_*|)$. Averaging this integrable logarithm gives Eq.~\eqref{eq:width}, even for a band straddling the superradiant threshold.

With $v_0=1+\varsigma(1-\beta)/\beta$, rescaling the near hypergeometric solution at fixed $\beta>0$ gives, for $s_*\to0$,
\begin{align}
 \mathcal J&=\frac{(2k_0s_*)^{-2\ii\delta}}{\Rc_\delta e^{\pi\delta}}I_\delta+o(1),\notag\\
 I_\delta&=\frac{\beta^{-2\ii\delta}}{f_\delta(z(v_0))},\qquad
 I_\delta\big|_{\beta=0}=e^{-\varsigma\pi\delta}.
\end{align}
The endpoint follows from the Gamma ratio asymptotics, and the integrable inner coupling makes the normalized data continuous there. At large $y$ the limiting Frobenius expansions have uniform $O(1/y)$ errors for $\beta\in[0,1]$, so matching at fixed cuts and then enlarging the overlap gives uniform convergence. Since $|I_\delta|\leq e^{\pi\delta}$, $|\mathcal J|^2\leq C_1 C_{j_2}+o(1)<1$ uniformly near the Maxwell point. Finally $g+4|d_\omega|\geq (g+4W)|d_\omega|/W$ within the band and $\int_0^1|\ln\tau|\,d\tau=1$.

\emph{Broad bands in thermal units.}---Let $h_W=g+4W$ and $d_\omega=\varsigma W\tau$ with $0<\tau\le1$. For $g/h_W,h_W,x\to0$, $s_*/h_W\to\tau$ and $\beta\to0$. Write $C=C_1(\delta_M)$, $A_\varsigma=C e^{-2\varsigma\pi\delta_M}$, $B_M=C e^{-2\pi\delta_M}$, $q_\varsigma=\sqrt{A_\varsigma B_M}$, and $\psi_p=2\delta_p\ln(1/h_W)+\phi_p$. The uniform bound permits averaging down to $\tau=0$, and expanding $|1-q_\varsigma e^{\ii\psi_p}\tau^{-2\ii\delta_M}|^{-2}$ gives, for a flat band,
\begin{align}
 \overline P_p&=P_*+\operatorname{Re}\sum_{n\ge1}H_n e^{\ii n\psi_p}+o(1),\notag\\
 H_n&=\sum_{\varsigma=\pm1}\frac{(1-A_\varsigma)(1-B_M)q_\varsigma^n}
 {(1-q_\varsigma^2)(1-2\ii n\delta_M)} ,
\end{align}
where $P_*$ is common to both. For $\ln(1/h_W)=\xi u+O(1)$ the phase difference tends to $2\xi\lambda_*$, and the difference of the averages has a nonzero first harmonic since $H_1\ne0$ and $0<\xi\lambda_*<\pi$. Equation~\eqref{eq:wide} takes $2\delta_M\ln(1/h_W)+\phi_M=-\pi/2-\arg H_1$ modulo $2\pi$.

\emph{Physical accessory parameters.}---Let $Y_2=(\Delta R'+\sigma rR/\nu)/Q_r$; the pair $(R,Y_2)$ is regular at $Q_r=0$. In the basis diagonal at infinity the equation for $y=R/(2\nu^2)-Y_2/(2q)$ has an off diagonal entry proportional to $(r-r_A)/\Delta$, where
\begin{equation}
 r_A=\frac{q^2/\nu^2-xa^2+\nu^2 c^2}{2(q\sigma/\nu-x)} .
\end{equation}
For distinct points and nonzero denominators, $\psi=y\sqrt{\Delta/(r-r_A)}$ obeys Eq.~\eqref{eq:extended}. The shifted residue at $Z=1$ and the absence of a logarithm give
\begin{align}
 s_A&=\frac{\sigma r_A/\nu-qQ_r(r_A)/\nu^2+h_A/2}{r_A-r_-},\notag\\
 u_t&=(1-t)(a_0^2-s_A^2+L^2/4-\msw L)-\frac{D_t}{1-t}.
\end{align}
To see this, let $w=Z-1$ and $Q=-3/(4w^2)+c_1/w+c_0+O(w)$. The smaller exponent gives $\psi=w^{-1/2}(1+c_1w+\cdots)$, and the coefficient of $w^2$ drops out of its recurrence, leaving $c_1^2+c_0=0$. Inserting $c_1=s_A+1/2$ yields the stated $u_t$.

For the fused Nekrasov--Shatashvili prepotential $\mathcal F$~\cite{Nekrasov:2009rc,CompanionPRD}, the Matone relations read $u_0\equiv u_t+s_A+1/2=a_0^2+a_t^2+1/2-b^2+L\mathcal F_L$ and $u_t=a_0^2+a_t^2-1/4-\Bz^2+t\mathcal F_t$; we determine $b$ from the first relation and use the second to check truncation.

\emph{Finite spin connection.}---Let $a_+=a_0$, $a_-=a_t$ and continue $\ell_\Lambda=\log(2qg)-\ii\pi$ from the real axis. The channel ratio is~\cite{Bonelli:2022ten,CompanionPRD}
\begin{align}
 X={}&\frac{4\Bz^2}{L}\,e^{2\Bz\ell_\Lambda-\partial_b\mathcal F}
 \left[\frac{\Gamma(-2\Bz)}{\Gamma(2\Bz)}\right]^2
 \frac{\Gamma(\Bz+\msw)}{\Gamma(1-\Bz+\msw)}
 \notag\\
 &\times\prod_{\pm}
 \frac{\Gamma(\tfrac12+\Bz-a_+\pm a_-)}
      {\Gamma(\tfrac12-\Bz-a_+\pm a_-)} .
\end{align}
Here $\partial_b$ differentiates along $b_1=b+1/2$, $b_2=b$. A finite Laurent recursion at fixed trace gives the positive orders in $t$ without expanding in $L$~\cite{CompanionPRD}.

The two node formula contains the factor $t e^{2b\ell_\Lambda}$, equal to $e^{2\Bz\ell_\Lambda}/L$ since $e^{\ell_\Lambda}=tL$. As $g=8\pi r_+T_H$, this isolates the running power in Eq.~\eqref{eq:qnm} without expanding its phase.

The two terms in $1+X$ are proportional to $H_+F_-$ and $-H_-F_+$ in the composite eigenbasis, fixing $\mathcal J=-1/X$. For $\Bz=\ii\eta$, $\eta>0$, the real frequency identity~\eqref{eq:refl} then gives the exact form of Eq.~\eqref{eq:power} with
\begin{equation}
 A=C_{2\omega} C_{v-2\omega},\qquad
 B=e^{-2\pi\eta}C_{(2\omega^2-x)/k},
\end{equation}
where $\delta$ in $C_j$ is replaced by $\eta$.

The moduli follow from the monodromy. Choose conjugate eigenvectors of the counterclockwise horizon pair monodromy matrix $\mathsf M$ with eigenvalues $-l^{-1},-l$, where $l=e^{2\pi\eta}$. The outer horizon matrix has eigenvectors $H,\bar H$ with eigenvalues $h_v=e^{\pi v}$ and $h_v^{-1}$. Expressing the inner horizon trace in the composite basis gives
\begin{equation}
 2\cosh[\pi(v-4\omega)]=
 \frac{A[lh_v+(lh_v)^{-1}]-(h_v/l+l/h_v)}{1-A}.
\end{equation}
This fixes $A$, with $v=0$ taken by continuity. For $B$, let $[\,\cdot\,,\cdot\,]$ denote the determinant of two first order columns and $\alpha=(2\omega^2-x)/k$. Then
\begin{equation}
 \frac{[\mathsf M F,\bar F]}{[F,\bar F]}
   =\frac{-l^{-1}+Bl}{1-B}=e^{-2\pi\alpha}.
\end{equation}
Continuing the outgoing and incoming waves through their respective decaying sectors to the negative real ray cancels the exponentials, and the factors $r^{\pm\ii\alpha}$ each contribute $e^{-\pi\alpha}$~\cite{CompanionPRD}. The solution has $0<B<1$ and identifies the outward eigenline.

\end{document}